\documentclass[12pt]{article}

\usepackage{fancyhdr,titlesec,geometry,ragged2e}
\usepackage[dvipsnames]{xcolor}
\usepackage[many]{tcolorbox}
\usepackage{layout}
\usepackage{lipsum}
\usepackage{hyperref}
\usepackage{algorithm}
\usepackage{algpseudocode}
\hypersetup{
  colorlinks,                
  citecolor=red,
  linkcolor=blue,
  linktoc=all,
  urlcolor=.
}

\usepackage[T1]{fontenc}                            
\usepackage{lmodern,mathrsfs}

\usepackage[shortlabels]{enumitem}
\usepackage{mathtools,amssymb,amsfonts,amsthm,bm,mathrsfs}
\usepackage{amsmath} 
\usepackage{array,tabularx,booktabs}                
\usepackage{graphicx,wrapfig,float,caption,epsfig}         
\usepackage{setspace,multicol}                      
\usepackage{tikz,tikz-cd,physics,cancel}            
\usepackage{circuitikz}
\usepackage{esint}
\allowdisplaybreaks

\usepackage{parskip}
\DeclareGraphicsExtensions{.pdf,.png,.jpg}
\usepackage{geometry}
\renewcommand{\thefootnote}{\arabic{footnote}}

\titleformat{\section}[hang]{\normalfont\large\bfseries}{\thesection.}{3mm}{}
\titlespacing{\section}{0mm}{15mm}{4mm}

\titleformat{\subsection}[hang]{\normalfont\bfseries}{\thesubsection}{2mm}{}
\titlespacing{\subsection}{0mm}{10mm}{4mm}

\titleformat{\subsubsection}[hang]{\normalfont\bfseries}{\thesubsubsection}{5mm}{}
\titlespacing{\subsubsection}{0mm}{5mm}{1mm}

\newtheoremstyle{thmstyle}
{7pt} 
{3pt} 
{} 
{} 
{\bfseries} 
{.} 
{0.5em} 
{} 

\theoremstyle{remark}{

}

\theoremstyle{thmstyle}{
\newtheorem{definition}{Definition}[section]
\newtheorem{theorem}{Theorem}[section]
\newtheorem{proposition}{Proposition}[section]
\newtheorem{lemma}{Lemma}[section]

}

\numberwithin{equation}{section}

\newlength{\extraspace}
\newlength{\extraspaces}
\newcommand{\be}{\begin{equation}
\addtolength{\abovedisplayskip}{\extraspaces}
\addtolength{\belowdisplayskip}{\extraspaces}
\addtolength{\abovedisplayshortskip}{\extraspace}
\addtolength{\belowdisplayshortskip}{\extraspace}}
\newcommand{\ee}{\end{equation}}
\newcommand{\ba}{\begin{eqnarray}
\addtolength{\abovedisplayskip}{\extraspaces}
\addtolength{\belowdisplayskip}{\extraspaces}
\addtolength{\abovedisplayshortskip}{\extraspace}
\addtolength{\belowdisplayshortskip}{\extraspace}}
\newcommand{\ea}{\end{eqnarray}}
\newcommand{\bas}{\begin{eqnarray*}
\addtolength{\abovedisplayskip}{\extraspaces}
\addtolength{\belowdisplayskip}{\extraspaces}
\addtolength{\abovedisplayshortskip}{\extraspace}
\addtolength{\belowdisplayshortskip}{\extraspace}}
\newcommand{\eas}{\end{eqnarray*}}

\newcommand{\ra}{\rightarrow}

\newcommand{\nonum}{\nonumber \\[1.5mm]}
\newcommand{\is }{&\!\!=\!\!&} 
\newcommand{\isa}{ & = } 

\DeclarePairedDelimiterX\set[1]\lbrace\rbrace{\def\given{\;\delimsize\vert\;}#1}

\newcommand{\ph}{\phi}

\newcommand{\mcL}{{\mathcal{L}}}

\newcommand{\mcP}{{\mathcal{P}}}

\newcommand{\cL}{{\cal L}}

\newcommand{\cP}{{\cal P}}

\newcommand{\cS}{{\cal S}}
\newcommand{\cT}{{\cal T}}

\newcommand{\N}{\mathbb{N}}

\newcommand{\R}{\mathbb{R}}

\newcommand{\bbZ}{{\mathbb{Z}}}

\def\fnum@figure{\textbf{\figurename\nobreakspace\thefigure}}
\def\fnum@table{\textbf{\tablename\nobreakspace\thetable}}

\floatstyle{ruled}
\newfloat{subalgorithm}{htbp}{losa}
\floatname{subalgorithm}{Subalgorithm}



\begin{document}
	
\begin{titlepage}
	
\renewcommand{\thefootnote}{\fnsymbol{footnote}}
\makebox[1cm]{}
\vspace{1cm}

\begin{center}
  \mbox{{\Large \bf  Efficient generation of one-line
  irreducible graphs}}\\[3mm]
  \vspace{2.5cm}

{\sc Rudrajit Banerjee}\footnote[1]{email:
\ttfamily\href{mailto:rbanerjee@centenary.edu}{\textcolor{black}{rbanerjee@centenary.edu}}},${}^{1,2}$
{\sc Sahara Moses},${}^3$ 
{\sc and}
{\sc Max Niedermaier}\footnote[3]{email:
\ttfamily\href{mailto:mnie@pitt.edu}{\textcolor{black}{mnie@pitt.edu}}}${}^3$
\\[8mm]
{\small\sl $^1$Centenary College of Louisiana,}\\
{\small\sl 2911 Centenary Boulevard}\\
{\small \sl Shreveport, LA 71104, USA}
\\[5mm]
{\small\sl $^2$Okinawa Institute of Science and Technology Graduate University,}\\
{\small\sl 1919-1, Tancha, Onna, Kunigami District}\\
{\small \sl Okinawa 904-0495, Japan}
\\[5mm]
{\small\sl $^3$Department of Physics and Astronomy}\\
{\small\sl University of Pittsburgh, 100 Allen Hall}\\
{\small\sl Pittsburgh, PA 15260, USA}
\vspace{16mm}

		
{\bf Abstract} \\[5mm]
\begin{quote}
Non-perturbative methods in statistical mechanics and quantum field theory
known as linked cluster, strong coupling, or hopping expansions require the
generation of one-line irreducible multigraphs organized by
the number of lines (edges) not nodes (vertices). We present a recursive
algorithm that generates all non-isomorphic $l$ line graphs of this type
from the set of $l-2$ and $l-1$ line graphs. The number of these
graphs as a function of $l$ defines a new numerical sequence on which
results up to $l=17$ are reported. The algorithm is implemented in
{\tt Python} and allows for the convenient use and analysis of the
generated graphs. The code, a user manual, and the (compressed)
graph lists are available on {\tt Github}.  
\end{quote} 
\end{center}
\vfill

\setcounter{footnote}{0}
\end{titlepage}

\section{Introduction}

Graph theoretical methods are prevalent in statistical mechanics and
quantum field theory. The most familiar graphs are Feynman diagrams,
which are described in virtually every textbook. They allow for the 
efficient organization of a perturbative or weak coupling expansion
around a non-interacting system. The graphs are colored (involve
different types of lines and vertices), depend on the nature 
of the selfinteraction, and are assigned a formula according to certain
(Feynman) rules. A generation package based on {\tt Nauty}
exists for comparatively high, $O(10)$, orders \cite{Feyngen}. From a
theoretical point of view one can focus on the so-called 
Legendre effective action $\Gamma$, which can be evaluated
as a sum of terms associated with one-line irreducible
Feynman diagrams. See e.g.~\cite{ZinnJustin} for an exposition at
the interface between statistical mechanics and quantum field theory. 

These results have lesser known non-perturbative counterparts,
arising in the context of `linked cluster' or `hopping' expansions
\cite{Wortis,ReiszLRH,Clusterbook}. Aiming again at the Legendre
effective action, its linked cluster expansion turns out to be
governed by a different class of one-line irreducible graphs, and
the goal of the present note is to present an effective ab-initio
algorithm for their generation. To fix ideas, consider a self-interacting
scalar field theory on
a $D$-dimensional hypercubic lattice (identified with $\mathbb{Z}^D$)
in a dimensionless formulation. The action is decomposed according to 
\begin{equation}
\label{i2}
S[\chi] = \sum_x s[\chi_x] + \frac{\kappa}{2}
\sum_{x,y} \chi_y \ell_{xy} \chi_x\,.
\end{equation}
Here, $s:\R \ra \R$ is a non-negative function that collects
all terms from the original lattice action referring to a
single site. It may be arbitrarily non linear, no expansion 
in small coupling parameters enters. 
Further, $\ell_{xy}$, $x,\,y\in \bbZ^D$,  is the linking matrix between distinct lattice sites ($\ell_{xx} = 0$).
The hopping parameter $\kappa>0$
may arise as a dimensionless combination of the original mass,
coupling parameters, and the lattice spacing, but  it may also be
introduced directly to count powers of $\ell_{xy}$. A fundamental
lattice action would only connect nearest neighbors
on the lattice.
One can however also make contact
to the Functional Renormalization Group \cite{FRGbook} by 
allowing $\ell_{xy} = \ell_{xy}(k)$ to be long range and to
depend on an external control parameter
\cite{MDupuis,BanerjeeLatt}. The Legendre effective action
in this framework is organized in powers of the hopping parameter,
viz. $\Gamma[\phi] = \Gamma_0[\phi] + \sum_{l \geq 1} \kappa^l \Gamma_l[\phi]$,
and the goal is to compute the $\Gamma_l$'s from $\Gamma_0$,
where the latter can be assumed as known from the solution of
the single-site model. From first principles one can
obtain a recursion relation, which is however prohibitively
difficult to iterate even by computer algebra. 

A closed solution of the recursion in graph theoretical
terms was presented in \cite{Graphpaper}. We quote the
precise result later on and illustrate here the construction
to low orders:
\ba
        \label{grule3.1}
	\Gamma[\ph]&=&\,
	\begin{tikzpicture}
	\filldraw[black] (0,0.5) circle (2pt) ;
	\end{tikzpicture}\,
        -\frac{1}{4}\,
        \begin{tikzpicture}
        \draw[black, thick] (0,0) edge[bend left=30] (1,0);
        \draw[black, thick] (0,0) edge[bend right=30] (1,0);
        \filldraw[black] (0,0) circle (2pt) ;
        \filldraw[black] (1,0) circle (2pt) ;
        \end{tikzpicture}\,
	+\frac{1}{12}\,
	\begin{tikzpicture}
	\draw[black, thick] (0,0) edge (1,0);
	\draw[black, thick] (0,0) edge[bend left=30] (1,0);
        \draw[black, thick] (0,0) edge[bend right=30] (1,0);
        \filldraw[black] (0,0) circle (2pt) ;
        \filldraw[black] (1,0) circle (2pt) ;
        \end{tikzpicture}\,
        +\frac{1}{6}\,
	\begin{tikzpicture}
        \draw[black, thick] (0,0) -- (0.5,0.5);
        \draw[black, thick] (0.5,0.5) -- (1,0);
        \draw[black, thick] (0,0) -- (1,0);
	\filldraw[black] (0,0) circle (2pt) ;
	\filldraw[black] (0.5,0.5) circle (2pt) ;
        \filldraw[black] (1,0) circle (2pt) ;
        \end{tikzpicture}\,
        +O(\kappa^4).
\ea
The nodes represent lattice points, pairs of which are connected
by one or more undirected lines, each carrying a $\kappa \ell_{xy}$
factor. The graphs are one-line irreducible (1-LI), meaning that
cutting any single line still results in a connected graph. 
They may however be one-vertex reducible, i.e.~fall apart if
one node (together with its incident edges) is removed. Such
vertices are called articulation points.
To each such graph a formula is assigned according to a
certain rule, which involves a subrule invoking tree graphs
for each articulation point.

In order to implement this procedure in practice, all one-line
irreducible graphs with $l$ lines need to be generated,
without additional constraints. Despite the naturalness of the problem,
we have not been able to locate in the literature a dedicated
ab-initio program doing that. Here we present two algorithms:
one is recursive and builds the 1-LI graphs with $l$ lines from those with
$l\!-\!1$ and $l\!-\!2$ lines. The other one starts from the
connected simple graphs with at most $l$ nodes. The connected
simple graphs are a standard type for which tabulated results exist. 

The paper is organized as follows. In Section \ref{sec_results} we first summarize the salient graph theoretical notions and motivate the focus on the 1-LI graphs through their use in linked cluster expansions, highlighting a variant thereof for the Legendre effective action. We proceed to describe and prove the two before-mentioned generation algorithms. Section \ref{sec_implement} provides a pseudo-code description of the algorithms  and the relevant resources for their {\ttfamily Python} implementation. A comment on open problems is offered in the Conclusions.


\section{Results and Algorithms} 
\label{sec_results}

The set of otherwise unconstrained 1-LI graphs is a very natural
class of graphs. For definiteness we present some details on
the application \eqref{grule3.1} outlined before,
together with a brief graph glossary.

\begin{definition}
A multigraph $G=(V,E,\theta)$ is a triple where

\begin{itemize}[leftmargin=5mm, rightmargin=-0mm]
  \item $V\neq \emptyset$ is a finite set, the {\itshape vertex set} or {\itshape node set}.
  \item $E$ is a finite set, disjoint from $V$, called  the {\itshape edge set} or {\itshape link set}.
  \item The {\itshape incidence mapping} $\theta: E\to \mcP_2(V)$, with $\mcP_2(V):= \set{\tilde{V}\subseteq V \given |\tilde V| = 2}$, assigns edges to unordered pairs of vertices (thereby `linking' them).
\end{itemize}

\end{definition}
Note that self-loops linking a node directly to itself are excluded. 
A (multi)graph is called {\itshape simple} if $\theta$ is injective, which which case each edge $e$ may be uniquely identified with the pair of vertices $\set{v,v'}$ it links. Thus, for a simple graph one may simply identify $E\subseteq \mcP_2(V)$ so that $\theta$ is an inclusion, and regard the graph as  specified by a pair $G= (V,E)$.

The {\itshape degree} (or valency or number of  incident lines) $d(v)$
of a vertex $v \in V$ is the cardinality of the set  $\set{e \in E \given v \in \theta(e)}$. 
If $|V|_k$ is the cardinality of $\set{v \in V \given d(v) = k}$   one has $2 |E| = \sum_k k |V|_k$.
A graph $G' = (V',E',\theta')$  is  called a {\itshape subgraph}
of the graph $G = (V,E,\theta)$ if
$V'\subseteq V,\,E'\subseteq E$ and $\theta'=\theta|_{E'}$.

Next, a graph  $G = (V,E,\theta)$
is said to be {\itshape connected} if for any pair of distinct vertices $v,\,w$, there exists a finite sequence of vertices $v_0=v,\,\ldots,\,v_n = w$ (called a path) such that for any $1\leq j\leq n$ the pair of vertices $v_{j-1}$ and $v_j$ are linked by an edge (in terms of the incidence map, $\set{v_{j-1},\,v_j}\in \text{ran}\theta$).
A path with $v_0 =v_n$ and all $v_j$, $1\leq j \leq n$, distinct is called a
{\it cycle}. 
	A {\it tree} $T$ is a connected simple graph without cycles;
	in particular $|V| - |E| =1$ holds. 
	A connected graph $G =  (V,E,\theta)$ is called {\itshape one-line irreducible} (1-LI), or  {\itshape 2-edge connected}, if every subgraph  obtained by the deletion of a single edge remains connected.
	Similarly, for a graph $G$ let 
 $G\backslash \{v\}$ be the subgraph obtained by deleting $v$ 
	and all edges $e\in E$ with $v\in \theta(e)$.  For a connected
        graph $G = (V,E, \theta)$ 
	a vertex $v \in V$ is called an {\it articulation point} if the 
	$G\backslash \{v\}$ is disconnected. A connected graph without 
	articulation points is called {\itshape one-vertex irreducible} (1-VI).

Two (multi)graphs $G=(V,E,\theta)$ and $G'=(V',E',\theta')$ are said to be {\itshape isomorphic} if there exist bijections $\pi_1:V\to V'$, $\pi_2:E\to E'$, which interact with the incidence maps $\theta,\,\theta'$ so that the following diagram commutes
\begin{equation}\label{bip2}
\begin{tikzcd}[column sep=large, row sep=large,
               every label/.append style={font=\normalsize}]
\mcP_2(V) \arrow[r, "\hat{\pi}_1"]  & \mcP_2(V')  \\
E \arrow[r, "\pi_2"]\arrow[u, "\theta"] & E' \arrow[u, "\theta'" ']
\end{tikzcd}\,,
\end{equation}
where  $\hat{\pi}_1:\mcP_2(V)\to \mcP_2(V')$  is the bijection $\set{v,\,w}\mapsto \set{\pi_1(v),\,\pi_1(w)}$ induced by the vertex bijection $\pi_1$.
In other words, commutativity of \eqref{bip2} means that vertices $v,\,w$ are linked in $G$ {\itshape iff} $\pi_1(v)$ and $\pi_1(w)$ are linked in $G'$.
For simple graphs (where $E\subset \mcP_2(V)$) the incidence maps are  inclusions, wherein isomorphism  means that $\hat{\pi}_1|_{E}$ defines a bijection between $E$ and $E'$.
The symmetry factor ${\rm Sym}(G)$ of a graph $G$ is the cardinality of its automorphism group (the group of isomorphisms $G\to G$).

An equivalent characterization is in terms of the $|V| \times |V|$ 
{\itshape adjacency matrix} $a(G)$. Upon fixing an arbitrary enumeration
of $V$, the  matrix element $a_{ij}$ is defined to be the number of edges
linking vertices $v_i$ and $v_j$. Then $G$ and $G'$ are isomorphic if
$a(G)$ and $a(G')$ coincide for some ordering of their vertices.

The number of vertices in a connected graph with $l$ edges is
between $2$ and $l$. We write $\cL_l$, $l \in \N$, for the set of
one-line  irreducible (1-LI) graphs with $l$ edges.
It is useful to decompose $\cL_l$ into disjoint subsets
according to the number of articulation vertices a graph contains.
Recall that an articulation vertex is a vertex which when
removed produces a disconnected graph, and a one-vertex irreducible (1-VI) graph is a connected graph without articulation vertices. 
The maximal number of articulation vertices in the 1-LI graphs $\cL_{\ell}$
is $\lfloor (\ell\! -\!2)/2\rfloor$. We write $\cL_{l,a}$ for the
set of 1-LI graphs with $l$ lines and $a$ articulation points,
$a =0, \ldots, \lfloor (\ell\! -\!2)/2\rfloor$. 

\pagebreak[4]

{\bf Theorem \cite{Graphpaper}.} Let $\Gamma[\phi] = \Gamma_0[\phi]
+ \sum_{l \geq 1} \kappa^l \Gamma_l[\phi]$ be the linked cluster
expansion of the Legendre effective action for a scalar lattice 
quantum field theory. 
Then $\Gamma_1[\phi]=0$, and 
for any $l \geq 2$ 
\ba
\label{i4}
\Gamma_{l}[\phi] \is \sum_{L= (V,E,\theta) \in \cL_{l}} \frac{(-)^{l+1}}{{\rm Sym}(L)}
\prod_{e \in E} \ell_{\theta(e)} \prod_{v \in V}  \mu^{\Gamma}(v|B)
\nonum
\mu^{\Gamma}(v|B) \is  \sum_{n=1}^{|I(v)|} \sum_{T \in \cT(B(v),n)} (-)^{s(T)}
\frac{|{\rm Perm}(B(v))|}{{\rm Sym}(T)} \mu(T)\,.
\ea
In the first line an unconstrained sum over the lattice points associated
with the vertices is tacit. The displayed sum is over all 
one-line irreducible graphs with $l$ edges, $\cL_l$. 
For each $L \in \cL_l$,  ${\rm Sym}(L)$ is the symmetry factor of $L$.
In the second line, for any $L = (V,E, \theta) \in \cL_{l}$ and
any vertex $v \in V$ one considers the decomposition of $L$ into
$|I(v)|$ one-vertex irreducible subgraphs, each containing a copy of
$v$. The set $B(v)$ of copies is used to label a class of {\it tree}
graphs $\cT(B(v),n),\, n=1,\ldots, |I(v)|$. To each $T \in \cT(B(v),n)$
two integers $s(T)$ and ${\rm Perm}(B(v))/{\rm Sym}(T)$ are assigned.
Finally, $\mu(T)$ is a weight computed from $\Gamma_0[\phi]$ that 
depends only on the value of $\phi$ at $v$.

\subsection{Recursive generation algorithm} 

The main input for the implementation of the above `graph transform' are the sets 
$\cL_l$ of 1-LI graphs. While there are many algorithms that generate tree graphs, 
we are not aware of any published generation principle for the $\cL_l$ graphs 
or estimates on the number $|\cL_l|$ of these graphs. Although indirectly
related to the `one-particle irreducible' Feynman graphs \cite{Feyngen,ZinnJustin}, 
the graphs in $\cL_l$ are different. A recursive algorithm to 
generate $\cL_l$ will be based on the following result.

\begin{theorem}\label{thgen}
For $l \geq 3$, the set $\cL_{l}$ of 1-LI graphs with $|E|=l$ 
edges may be generated (redundantly) from the lower order  graph
sets $\cL_{l-1}$ and $\cL_{l-2}$ by the following operations
(see (\ref{grule3.1}) for $\mcL_1 = \emptyset$ and $\cL_2$).
\begin{enumerate}[leftmargin=10mm, rightmargin=-0mm, label={\rm (\roman*)}]
\item Add a bubble 
\begin{tikzpicture}
\draw[gray, thick] (0,0) edge[bend left=30] (0.75,0);
\draw[gray, thick] (0,0) edge[bend right=30] (0.75,0);
\filldraw[black] (0,0) circle (2pt) ;
\filldraw[black] (0.75,0) circle (2pt) ;
\end{tikzpicture} 
at a vertex to all $\cL_{l-2}$ graphs.
\item Insert a vertex in an existing edge of any 
$\cL_{l-1}$ graph. 
\item Add an edge connecting two existing vertices 
of any $\cL_{l-1}$ graph. 
\end{enumerate}
	
\end{theorem}

Before turning to the proof we introduce some notation and basic
facts. Let $G$ be a 1-LI multigraph with vertex set $V$.
For disjoint $U,U' \subset V$, let $m(U,U')$ be the number of edges
between $U$ and $U'$, counted with multiplicity. For $S \subset V$,
let $d(S) = m(S, V\backslash S)$ be the number of edges with exactly
one end in $S$; these edges form the {\it boundary} of $S$.  
Some basic properties of the $d$ function are:
(a) $d(S) = d(V\backslash S)$. (b) $d(S) \geq 2$ for every nonempty
proper subset $S$ of $V$. Indeed, if $d(S)$ were $0$, then $G$ would be
disconnected; if it were $1$, deleting one edge would disconnect $G$.
(c) For $S,T \subset V$ one has
\be
\label{dprop3} 
d(S) + d(T) \geq d(S \cap T) + d(S \cup T) \,. 
\ee
To see this, consider the disjoint decomposition
$V = A \cup B \cup C \cup D$, with $A = S \cap T$, $B = S \backslash T$,
$C = T \backslash S$, $D = V \backslash(S \cup T)$. Then
\ba
\label{dprop4}
d(S) \is m(A,C) + m(A,D) + m(B,C) + m(B,D)\,,
\nonum
d(S) \is m(A,B) + m(A,D) + m(B,C) + m(C,D)\,,
\nonum
d(S \cap T) \is m(A,B) + m(A,C) + m(A,D) \,,
\nonum
d(S \cup T) \is m(A,D) + m(B,D) + m(C,D) \,.
\ea 
Hence $d(S) + d(T) - d(S \cap T) - d(S \cup T) = 2 m(B,C) \geq 0$.

{\itshape Proof of Theorem \ref{thgen}.} Let us fix $l\geq 3$. It is
clear that the operations (i), (ii), (iii) generate elements of $\mcL_l$.
It remains to be shown that {\itshape all} elements of $\mcL_l$ are 
generated by these operations. Therefore, fix an arbitrary $G\in \mcL_l$.

First, suppose that there is a vertex $v\in V(G)$ that has degree 2.
There are two possibilities: both edges connect $v$ to the same vertex
$v'$, or each edge connects $v$ to distinct vertices $v'$ and $v''$. In
the former case, $G$ arises from the $\mcL_{l-2}$ graph obtained by
deleting $v$ (and incident edges) by operation (i). In the latter case,
$G$ arises by application of operation (ii) to the $\mcL_{l-1}$ graph
where $v'$ and $v''$ are directly connected by an edge (i.e.~$v$ is absent).

We may thus assume that every vertex of $G$ has degree $\geq 3$. 
We claim: $(\ast)$ a 1-LI graph $G$ with minimum vertex degree $\geq 3$
always contains an edge $e$ such that the graph $G-e$ arising from $G$
by removing $e$
is still 1-LI. Once shown, this entails that $G$ lies in the range of the
operation (iii). To show $(\ast)$ we proceed by contradiction and assume
that deleting any one edge of $G$ destroys one-line irreducibility.

We first note that every edge $e$ lies on the boundary of some
set $T \subset V$ with
$d(T) =2$: by assumption, for any edge $e$ the graph $G -e$ is connected
but not 1-LI,
so it has an edge $e'$ whose deletion disconnects it. Let $T$ be the
vertex set of one of the two components of $G - e - e'$. Only
$e$ and $e'$ can join $T$ to $V \backslash T$, so $d(T) \leq 2$,
and $d(T) =2$ by property (b) of the $d$ function. Hence $e$ and $e'$
have exactly one end in $T$.

The previous step shows that there are nonempty proper subsets of $V$ with $d=2$. Choose $S$ to be one with the smallest cardinality. Since all vertices have degree $\geq 3$, $S$ cannot be a singleton, i.e., $|S|\geq 2$. Let $k$ be the number of edges with both ends in $S$,
counted with multiplicity. We show that $k>0$ and then shall select an edge $e$ from one of these. Summing degrees over $S$ gives
$2 k + d(S) = \sum_{v \in S} {\rm deg}(v) \geq 3|S|$. Combined with
property (b) one gets $k \geq 3|S|/2 -1 >0$. Thus, there exists an edge $e$ with both ends in $S$.

Next, we cut the subgraph associated to $S$ along the edge $e$: by the initial step there is a set $T$ with
$d(T) =2$ and $e$ on its boundary. One end of $e$ lies in $S \cap T$
and the other in $S\backslash T$. Hence both of these sets are
nonempty, and both are proper subsets of $V$. This leaves two
possibilities, either $S \cup T \neq V$ or $S \cup T =V$. 

If $S \cup T \neq V$, both $S \cap T$ and $S \cup T$ are
nonempty proper subsets of $V$. By (b) and (c) we conclude
\be
4 = d(S) + d(T) \geq d(S \cap T) + d(S\cup T) \geq 2 + 2 \,.
\ee
This means $d(S \cap T) =2$. But $S \cap T$ has fewer vertices
that $S$, contradicting the definition of $S$. 
This leaves $S \cup T =V$. Then $S\backslash T = V \backslash T$,
so $d(S\backslash T) = d(V\backslash T) = d(T) =2$ by (a). But
$S\backslash T$ has fewer vertices than $S$, again in contradiction
with the choice of $S$. Hence we always encounter a contradiction
and the initial premise must be wrong. This shows $(\ast)$, which 
completes the proof.  
\qed

\medskip
The procedure generates the same 1-LI graph several times and needs to
be augmented in a last step (iv) by deleting multiples. A  
quantitative sense for this redundancy can be obtained
by glancing at Table \ref{redundancytable}.

\begin{table}[htb]
\centering

\begin{tabular}{|c|c|c|c|c|c|c|}
\hline
$l$ & $|\cL_l|$ & |(i)| & |(ii)| & |(iii)| & $|P_l|/|\cL_l|$ 
\\ 
\hline\\[-4.5mm]
$4$ & $4$ & $2$ &  $3\times 2$ & $4$ & 3.0\\
$8$ & $175$ & $92$ &  $7\times 56$ &  466 & 5.4\\
$12$ & $29,117$ & $11,944$ &  $11\times 7320$ & 139,297 & 8.0\\
$16$& $11,262,713$ & $4,316,630$ &  $15\times 2,396,645$ & 81,746,469 & 10.8 
\\\hline
\end{tabular}
\caption{\small Number of graphs generated by steps
  (i), (ii), (iii) and the ratio of the total number of
  proposed graphs 
  $|P_l|$ = |(i)| + |(ii)| + |(iii)| to $|\cL_l|$.} 
\label{redundancytable}
\end{table}

At $l=16$ around $11$ times more graphs are generated than
are in the final non-redundant list $\cL_l$. Here, |(i)|
is the number of graphs produced by steps (i), which is simply
equal to the total number of nodes in all the graphs from $\cL_{l-2}$.
Similarly, |(ii)| is the number of graphs produced by step (ii),
which equals the total number of edges in all the $\cL_{l-1}$ graphs,
i.e.~$(l-1)|\cL_{l-1}|$. The last term |(iii)| is proportional to the
sum of the number of pairs of nodes in the graphs $\cL_{l-1}$.
Finally, we record the ratio $|P_l|/|\cL_l|$, where
$|P_l|$ = |(i)| + |(ii)| + |(iii)| is the total number of
proposed graphs. One sees that (ii) and (iii) are the dominant
source of redundancy. Moreover, one expects that the multiple lines
in an individual $\cL_{l-1}$ graph when subjected to rule (ii), (iii)
are the primary contributors to |(ii)|, |(iii)|.

A variant of the procedure described in Theorem \ref{thgen} has been
implemented in {\tt Python} and was used to generate the $\cL_l$ graphs
for $l$ up to $17$. We made no attempt to preclude the generation
  of multiples, because their elimination incurs small computational
  cost. However, a considerable speed-up could be achieved by mapping the
multi-graphs into bipartite simple graphs and subsequent use of the canonical labeling
from \cite{Canlabel, McKayIso1, McKayIso2}. The latter eliminates the need to explicitly check for graph isomorphism,
while the design of the present  algorithm does not require to test one-line irreducibility.
A more  detailed account of the implementation will be given in Section \ref{sec_implement}.

The tally is reported in Table \ref{1LItable} below.  
\bigskip

\begin{table}[htb] 
\centering

\begin{tabular}{|c|c|c|}
\hline
$l$ & $|\cL_l|$ & $|\cS_l|$ 
\\ 
\hline\\[-4.5mm]
2 & 1 &  1 \\
3 & 2 &  3 \\
4 & 4 &  5 \\
5 & 8 &  12 \\
6 & 23 &  30 \\
7 & 56 & 79 \\
8 & 175 & 227 \\
9 & 560 & 710 \\
10 & 1968 & 2322 \\
11 & 7320 & 8071 \\
12 & 29,117 & 29,503 \\
13 & 121,180 & 112,822 \\
14 & 528,591 & 450,141\\
15 & 2,396,645  & 1,867,871 \\
16 & 11,262,713  & 8,037,472 \\
17 & 54,664,602 & 35,787,667  
\\\hline
\end{tabular}
\caption{\small Tally of one-line irreducible connected multigraphs with
  $l$ lines. The number $|\cS_l|$ of  connected simple graphs with $l$ lines
(Sloan sequence A002905) is offered for comparison.} 
\label{1LItable}
\end{table}
The sequence $|\cL_l|$, $l \in \N$, is not in the Sloan online encyclopedia
of integer sequences, {\tt https://oeis.org}. We are also not aware of
any theoretical results concerning the rate of growth of $|\cL_l|$,
$l \in \N$. Since the 1-LI graphs start at $l=2$ and the small $l$ are
presumed atypical, we fitted the logarithm of the $ 10 \leq l \leq 17$
data to a power law. This suggests a super-exponential growth
of the form 
\be
\label{Nfit} 
|\cL_l| = \exp\{\alpha (l\!-\!2)^{\beta} + \gamma\}\,,
\quad \alpha \approx 0.49,\;\beta \approx 1.34,\; \gamma \approx - 0.21\,. 
\ee


\subsection{From connected simple graphs to 1-LI multigraphs}

Much of the graph literature focuses on simple graphs as building blocks,
so it may be instructive to include a generation principle
for the 1-LI multigraphs from simple ones. The closest simple cousins
to our $|\cL_l|$ sequence seem to be 
A001349 (the number of connected simple graphs with $n$ unlabeled vertices:
$1,1,2,6,21,112,853,$ $11117,261080$, for $n =1,2,3,4,5,6,7,8,9$) and
A002905 (the number of connected simple graphs with $l$ edges:
$1,1,1,3,5,12,30,79,227$ for $l=1,2,3,4,5,6,7,8,9$).
The graphs in the A001349 sequence (with $n \leq 11$) and
the graphs in the A002905 sequence (with $l \leq 18$) sequences are
available in a compressed format at McKay's site \cite{McKay}. They 
have been uncompressed and converted into {\ttfamily Python} format
to form the input of the alternative generation algorithm below.

The following procedure generates all 1-LI graphs with $l$ edges
(in an inefficient but foolproof manner). 
Writing $\mathcal{S}(n)$ for the set of  connected simple graphs with $n$ vertices,
one has the result:
\begin{proposition} \label{stoLI} For $l \geq 2$, the set $\cL_l$ of 1-LI graphs with
  $l$ edges can be generated from $\mathcal{S}(n),\, 2 \leq n \leq l$, by the
  following steps: 
\begin{enumerate}[leftmargin=10mm, rightmargin=-0mm, label=\rm (\roman*)]
  \item Form the union of the elements of $\mathcal{S}(2),\,\mathcal{S}(3), \ldots, \,\mathcal{S}(l)$, and delete all graphs with more than $l$ edges in it. 
  \item To each graph in the resulting list with $k\leq l$ edges add
  $l - k$ edges in all possible ways between existing vertices.
  
  \item In the resulting list delete all graphs which are not 1-LI.

\end{enumerate}
\end{proposition} 

{\it Proof.} 
Recall the notation $|E|$ for the number of edges and $|V|$ for the
number of vertices. A graph in $\cL_l$ has between $2$ and $l$ vertices,
so one can focus on these numbers of vertices in the first step. 
Step (i) produces a list of all simple graphs with
$|E|\leq l$ and $2 \leq |V| \leq l$. Step (ii) generates all connected
graphs with $|E|=l$ edges and $2 \leq |V| \leq l$ number of vertices.
Therefore, Step (iii) produces {\it all} graphs in $\cL_l$. The crucial
completeness can be seen as follows: given a graph in $\cL_l$
collapse all multi-edges to single ones. The result is a simple
graph with $2 \leq |V| \leq l$ vertices, which is therefore in the
list generated in Step (i). Clearly, by adding edges between existing
vertices the original $\cL_l$ graph can be recovered.  
\qed

The procedure has again been implemented in {\tt Python}
with $\mathcal{S}(n)$ taken from \cite{McKay}. The sets $\cL_l$,
$l=2,\ldots,10$, have been re-generated and were found to
coincide with those obtained via the recursive algorithm. 
This algorithm is not ab-initio and is included mainly to
highlight the relation to simple graphs and to provide a direct check
on the completeness of the list of $\cL_l$ graphs supplied
by Theorem \ref{thgen}. Its practicality rests in part on an
efficient subroutine to test for one-line irreducibility in step (iii).
To this end, we adapted Schmidt's 
linear time algorithm \cite{Schmidt} to multigraphs.

\section{Implementation notes}
\label{sec_implement}

The generation principles from Theorem \ref{thgen} and Proposition
\ref{stoLI} were implemented in
{\tt Python} drawing on {\tt NetworkX}. Here we present some details on
the implementation on the recursive algorithm. It turns out that a considerable
speed-up can be achieved by mapping the multi-graphs into bipartite simple graphs
and subsequent use of the canonical labeling from \cite{Canlabel,McKayIso1,McKayIso2}. 
The latter eliminates the need to explicitly check for graph isomorphism but rests on validity of the result presented in Theorem \ref{th_bip2} below, for which we could not locate a  published account.

\subsection{The mapping between multigraphs and bipartite graphs} 

\begin{definition}
A simple  graph $G=(V,E)$ is called {\itshape bipartite} if 
\begin{itemize}[leftmargin=5mm, rightmargin=-0mm]
  \item The vertex set $V$ can be decomposed into a pair of disjoint  non-empty subsets
\begin{align}\label{bip1}
V = U \cup W,\quad U\cap W = \emptyset\,.
\end{align}
\item The edges only link vertices in $U$ to vertices in $W$.
\end{itemize}

Such a decomposition is called a bipartition, and the $U,\,W$ are called its 
{\it part sets}.
\end{definition} 

While a general bipartite graph may admit multiple bipartitions, this is not the case if it is connected: a connected  bipartite graph $G=(V,E)$ admits a unique bipartition $V= U\cup W$, up to the exchange of $U$ and $W$.

The map taking a multigraph $G=(V,E,\theta)$ to a  bipartite graph $\bar{G} = (\bar{V},\bar{E})$ arises in two steps:
\begin{enumerate}[leftmargin=8mm, rightmargin=-0mm, label=(\roman*)]
  \item Define the bipartite graph vertex set
\begin{align}\label{bip3}
\bar{V} := V\cup E\,.
\end{align}
  \item Specify the edge set
\begin{align}\label{bip4}
\bar{E}:= \set{\set{e,v}\given e\in E \text{ and }v\in \theta(e)}\,.
\end{align}
\end{enumerate}
Since $V$ and $E$ are disjoint (by definition), relations \eqref{bip3}, \eqref{bip4}  specify a bipartition of $\bar{G}$.  It is easy to see that a connected multigraph is mapped to a connected bipartite graph, where, by the aforementioned fact, the latter's  bipartition is unique (up to interchange of $V$ and $E$ in \eqref{bip3}).
 Moreover, all the new `edge-nodes' $e\in \bar{V}$ have degree 2. Together, the prescription maps the set of connected multigraphs onto the set of connected (simple) bipartite graphs with one part set consisting only of degree-2 nodes.
Importantly, isomorphy is preserved in the following precise sense. 

\begin{theorem}\label{th_bip2}
Suppose $\bar{G} = (\bar{V}=V\cup E,\,\bar{E})$ and $\bar{G}' = (\bar{V}'=V'\cup E',\,\bar{E}')$ are bipartite graphs resulting from the multigraph-to-bipartite graph construction above applied to multigraphs $G = (V,E,\theta)$ and $G'= (V',E',\theta')$. Then $\bar{G}$ and $\bar{G}'$ isomorphic iff $G$ and $G'$ are isomorphic.
\end{theorem}

In order not to disrupt the exposition we relegate the proof
to Appendix \ref{app_A}.


\subsection{Pseudocode description and performance}  

In our {\ttfamily Python} implementation, graph edges and vertices
are manipulated as {\itshape lists} (effectively used as multisets here),
where identical entries can occur
multiple times. Thus, instead of the incidence map $\theta$ above,
the edge list contains all vertex pairings, including repetitions.
In this section, therefore, a multigraph is regarded as a pair of
lists $G=(V,E)$.

\subsubsection{Recursive generation subalgorithms}

The following pseudocode spells out the schematic implementations of Steps (i), (ii), (iii) in Theorem \ref{thgen} in subalgorithms 1, 2, and 3, respectively.

\floatname{algorithm}{Subalgorithm}
\begin{algorithm}[H]
    \caption{
        \href{https://github.com/efficient-generation-of-1LI-graphs/1LI-graph-generation/blob/main/graph_utils.py\#L79-L94}
        {GenerateBubbleAdditionGraphs($G$)}
    }
    \label{subalg1}
    \begin{algorithmic}[1]
        \Require A 1-LI multigraph $G=(V,E)$ such that $|E|=l-2$
        \Ensure A list of candidate graphs with $l$ edges
    
        \State $L \gets [\,]$
        \State Let $w \notin V$ be a new vertex
    
        \ForAll{$v \in V$}
            \State $G' \gets
                (V \cup \{w\}, E \uplus \{\{v,w\},\{v,w\}\})$
            \State Append $G'$ to $L$
        \EndFor
    
        \State \Return $L$
    \end{algorithmic}
\end{algorithm}

\floatname{algorithm}{Subalgorithm}
\begin{algorithm}[H]
    \caption{
        \href{https://github.com/efficient-generation-of-1LI-graphs/1LI-graph-generation/blob/main/graph_utils.py\#L96-L112}
        {GenerateNewVertexGraphs($G$)}
    }
    \label{subalg2}
    \begin{algorithmic}[1]
        \Require A 1-LI multigraph $G=(V,E)$ such that $|E|=l-1$
        \Ensure A list of candidate graphs with $l$ edges
    
        \State $L \gets [\,]$
        \State Let $w \notin V$ be a new vertex
    
        \ForAll{$e=\{u,v\} \in E$}
    \State $G' \gets
        (V \cup \{w\},
        (E \setminus \{e\}) \uplus \{\{u,w\},\{w,v\}\})$
        \State Append $G'$ to $L$
    \EndFor
    
        \State \Return $L$
    \end{algorithmic}
\end{algorithm}

\floatname{algorithm}{Subalgorithm}
\begin{algorithm}[H]
    \caption{
        \href{https://github.com/efficient-generation-of-1LI-graphs/1LI-graph-generation/blob/main/graph_utils.py\#L114-L124}
        {GenerateNewEdgeGraphs($G$)}
    }
    \label{subalg3}
    \begin{algorithmic}[1]
        \Require A 1-LI multigraph $G=(V,E)$ such that $|E|=l-1$
        \Ensure A list of candidate graphs with $l$ edges
    
        \State $L \gets [\,]$
    
        \ForAll{$\{u,v\} \in \cP_2(V)$}
            \State $G' \gets (V,E \uplus \{\{u,v\}\})$
            \State Append $G'$ to $L$
        \EndFor
    
        \State \Return $L$
    \end{algorithmic}
\end{algorithm}

These subalgorithms generate 1-LI multigraphs, which are 
  processed further by the three nested helper algorithms below.
  The third of these (AcceptUniqueGraphs) contains an optional 1-LI  
  check to allow for alternative uses. In the present setting
  it is redundant as only 1-LI graphs are generated. The results enter the
  overall algorithm of Section \ref{ssec_alg3}.    

\subsubsection{Helper algorithms}
\setcounter{algorithm}{0}

\floatname{algorithm}{Helper Algorithm}
\begin{algorithm}[H]
\caption{
    \href{https://github.com/efficient-generation-of-1LI-graphs/1LI-graph-generation/blob/main/graph_utils.py\#L48-L77}
    {ToBipartiteGraph($G$)}
}
    \label{halg1}
    \begin{algorithmic}[1]
        \Require A multigraph $G=(V,E)$
        \Ensure A vertex-colored simple bipartite graph $B$, raise an error if the graph have a feature that is not supported i.e. if they contain self-loops
        \State $n \gets |V|$
        \State $m \gets |E|$
        \State Assign a unique integer ID to each vertex in $V$
        \State Initialize $B$ with $n+m$ vertices and no edges
    
        \ForAll{$e_k=\{u,v\} \in E$, indexed by $k=0,\ldots,m-1$}
            \If{$u=v$}
                \State \textbf{raise an error}
            \EndIf
    
            \State $w \gets n+k$
            \State Add edges $\{u,w\}$ and $\{v,w\}$ to $B$
        \EndFor
    
        \State Color vertices $0,\ldots,n-1$ as the first partition
        \State Color vertices $n,\ldots,n+m-1$ as the second partition
        \State \Return $B$
    \end{algorithmic}
\end{algorithm}

\floatname{algorithm}{Helper Algorithm}
\begin{algorithm}[H]
    \caption{
    \href{https://github.com/efficient-generation-of-1LI-graphs/1LI-graph-generation/blob/main/graph_utils.py\#L13-L15}    
    {GetGraphCertificate($G$)}
}
    \label{halg2}
    \begin{algorithmic}[1]
        \Require A multigraph $G$
        \Ensure A canonical certificate of $G$

        \State Construct the corresponding vertex-colored bipartite graph $B$ of $G$
        \State \Return the canonical certificate of $B$
    \end{algorithmic}
\end{algorithm}

\floatname{algorithm}{Helper Algorithm}
\begin{algorithm}[H]
    \caption{
        \href{https://github.com/efficient-generation-of-1LI-graphs/1LI-graph-generation/blob/main/graph_utils.py\#L17-L46}
        {AcceptUniqueGraphs($\mathcal{G}, \mathcal{C}, \mathcal{L}_l$)}
    }
    \label{halg3}
    \begin{algorithmic}[1]
        \Require A collection of candidate graphs $\mathcal{G}$,
        a set of canonical certificates $\mathcal{C}$,
        and a collection of accepted graphs $\mathcal{L}_l$
        \Ensure Updated collections $\mathcal{C}$ and $\mathcal{L}_l$

        \ForAll{$G \in \mathcal{G}$}
            \If{$G$ satisfies the required 1-LI condition}
                \State $c \gets$ GetGraphCertificate($G$)
                \If{$c \notin \mathcal{C}$}
                    \State $\mathcal{C} \gets \mathcal{C} \cup \{c\}$
                    \State $\mathcal{L}_l \gets \mathcal{L}_l \cup \{G\}$
                \EndIf
            \EndIf
        \EndFor

        \State \Return $\mathcal{C}, \mathcal{L}_l$
    \end{algorithmic}
\end{algorithm}

\subsubsection{Overall algorithm}
\label{ssec_alg3}
\setcounter{algorithm}{0}

\floatname{algorithm}{Algorithm}
\begin{algorithm}[H]
    \caption{
        \href{https://github.com/efficient-generation-of-1LI-graphs/1LI-graph-generation/blob/main/main.py}
        {GenerateGraphs($l$)}
    }
    \label{alg3}
    \begin{algorithmic}[1]
        \Require Target number of edges $l$ and the collections
            $\mathcal{L}_{l-2}$ and $\mathcal{L}_{l-1}$
        \Ensure The collection $\mathcal{L}_l$ of all
            nonisomorphic 1-LI graphs with $l$ edges

        \State $\mathcal{L}_l \gets \emptyset$
        \State $\mathcal{C} \gets \emptyset$

        \ForAll{$G \in \mathcal{L}_{l-2}$}
            \State Generate candidates by bubble addition to $G$
            \State Accept valid, previously unseen candidates
        \EndFor

        \ForAll{$G \in \mathcal{L}_{l-1}$}
            \State Generate candidates by new-edge addition to $G$
            \State Accept valid, previously unseen candidates
            \State Generate candidates by new-vertex addition to $G$
            \State Accept valid, previously unseen candidates
        \EndFor

        \State \Return $\mathcal{L}_l$
    \end{algorithmic}
\end{algorithm}

All of the source code used to generate these graphs is available on
GitHub\footnote[1]{https://github.com/efficient-generation-of-1LI-graphs},
as are all generated one-line irreducible graphs up to and including $l = 17$.
The implementation is such that no large intermediate data sets need 
to be held in RAM. The raw output files in {\tt Python} are large, but 
become very manageable upon conversion into the compressed sparse6 graph 
format. An overview over run times and output sizes is presented in Table \ref{geninfo2}.
The run times refer to PC type clock speeds and
the optimized algorithm operating on bipartite graphs without
the redundant 1-LI check. The use of bipartite graphs leads to a $2-20$
fold speed-up. The optional double-check of the 1-LI property
based on \cite{Schmidt} adds to the runtime.

\begin{table}[htb]
\centering
\begin{tabular}{|c|c|c|}
\hline
$l$      & run time $T_l$ & output size  \\ 
\hline\\[-4.5mm]
10 & <1 s &  40.6 KB \\
11 & 3 s & 315 KB \\
12 & 14 s & 639 KB \\
13 & 1 min 11 s & 2.74 MB \\
14 & 6 min  & 12.6 MB \\
15 & 31 min 39 s & 59.6 MB \\
16 & 4 h 4 min & 296 MB \\ 
17 & 28 h 40 min & 1.45 GB \\
\hline
\end{tabular}
\caption{\small Generation information. The run times refer to standard
  PC clock rates; output sizes refer to the compressed sparse6
  graph format.} 
\label{geninfo2}
\end{table}

The run times are obviously non-universal. In view of the
super-exponential growth (\ref{Nfit}) of the number of graphs 
and the overhead from Table \ref{redundancytable} one expects, however, typical run
times to grow correspondingly. A fit on the logarithm of the
$10 \leq l \leq 17$ data suggests for the run times, in seconds s,
a behavior  
$T_l \approx \exp\{\alpha (l\!-\!2)^\beta + \gamma\}\,{\rm s}$,  
with $\alpha \approx 0.12$, $\beta \approx 1.83$, $\gamma \approx -5.43$.

\section{Conclusions} 

Two generation algorithms were presented for one-line irreducible
multigraphs. One is recursive and generates ab-initio the $l$-line graphs
of this type from the set of $l-1$ and $l-2$ line graphs.  The second
algorithm uses as input the connected simple graphs with $n$ nodes,
for which efficient generation algorithms as well as tabulated results
are available. Both give coinciding results.

The algorithms fill a gap in the existing literature. One concrete application
to the linked cluster expansion of the Legendre effective action was
described. The 55 million graphs for $l=17$ are competitive with
earlier uses of linked cluster expansions to generalized susceptibilities
\cite{ReiszLRH,Clusterbook},  but capture information about the
full Legendre effective action rather than only one or two averaged  moments.
The sequence $|\cL_l|, l\in \N$,  is not in the Sloan survey, and
an empirical growth rate was presented, which awaits theoretical explanation.  
\bigskip

{\bf Acknowledgments.}  S.M. likes to thank the PittPACC group
for hospitality during the completion of this project. R.B. gratefully acknowledges support of the Mattie Allen Broyles Research Chair of Centenary College of Louisiana. The AI system
{\tt Claude} was used to organize some aspects of the proofs and 
to generate a (originally incorrect) proposal for the implementation
of the algorithm in \cite{Schmidt}. It was also used for the
literature search and the verification that no published algorithm
for 1-LI graphs appears to exist.  
\newpage

\appendix

\section{Proof of Theorem \ref{th_bip2}}
\label{app_A}

We prepare the following lemma.

\begin{lemma}\label{lm_bip1}
  Let $\bar{G}= (\bar{V},\bar{E})$ be a connected bipartite graph
  such that all nodes in $\bar{V}$ have degree $2$ (i.e.~$\bar{G}$ is
  2-regular) and let $\bar{V}= V\cup W$ its bipartition.
  Then $\bar{G}$ is a cycle graph, $|V|=|W|\geq 2$, and there is an
  automorphism of $\bar{G}$ such that the map $\psi:\bar{V}\to \bar{V}$
  splits into bijections $\psi|_V:V\to W$ and $\psi|_W:W\to V$.
\end{lemma}
    {\itshape Proof.} Let $|V|=N$. We shall show that $|V| = |W|=N\geq 2$,
    and along the way construct the map $\psi$. Fix an arbitrary node
    $v_1\in V$; since ${\rm deg}(v_1)=2$  and $\bar{G}$ is simple, there
    are two distinct adjacent nodes in $W$. Pick one of these, call it $w_1$.
    Then, $ {\rm deg}(w_1)=2$  and $\bar{G}$ is simple $\implies \exists\,
    v_2\in V-\set{v_1}$ adjacent to $w_1$. In particular, this establishes
    $N\geq2 $. Moreover, $ {\rm deg}(v_2)=2$  and $\bar{G}$ is simple
    $\implies \exists\,w_2\in W-\set{w_1}$ adjacent to $v_2$.  Thus,
    there are distinct nodes $v_1,\,v_2\in V$ and $w_1,\,w_2\in W$ such
    that the sequence $v_1w_1v_2w_2$ is a path in $\bar{G}$.

    Now, suppose that for some $2\leq j\leq N$ that there are distinct nodes
    $v_1,\ldots,v_j\in V$ and $w_1,\ldots,w_j\in W$ such that the sequence
    $v_1w_1\ldots v_j w_j$ is a path in $\bar{G}$. An immediate consequence is
\begin{align}\label{a_bip1}
&\forall\,2\leq k\leq j:\, v_k\text{ is adjacent to $w_{k-1}$ and $w_k$}\,,
\\[2mm]\label{a_bip2}
&\forall\,1\leq l<j:\, w_l\text{ is adjacent to $v_{l}$ and $v_{l+1}$}\,.
\end{align}
Then, there are two possibilities.

First, if $j=N$, then \eqref{a_bip1} together with $\bar{G}$ is simple and 2-regular entails $ v_1$  is adjacent to $w_N$. Thus, one has a cycle $v_1w_1\ldots v_Nw_N v_1$. Since $\bar{G}$ is 2-regular and connected, this cycle must exhaust all nodes in $\bar{G}$, entailing $|V|=|W|=N$ and thus $\bar{G}$ is a cyclic graph.

Else, if $j<N$, then \eqref{a_bip1} together with $\bar{G}$ is simple and 2-regular entails there is a node in $V-\set{v_2,\ldots, v_j}$ adjacent to $w_j$. Since $j<N$, this adjacent node cannot be $v_1$, as  then there would be a cycle $v_1w_1\ldots v_j w_j v_1$ that disconnects the 2-regular $\bar{G}$. Hence $\exists\,v_{j+1}\in V-\set{v_1,\ldots,v_j}$ adjacent to $w_j$. Next, \eqref{a_bip2} together with $\bar{G}$ is simple and 2-regular implies $\exists\,w_{j+1}\in W-\set{w_1,\ldots, w_j}$ adjacent to $v_{j+1}$. Hence, there is a path consisting of distinct vertices, $v_1w_1 \ldots v_j w_j v_{j+1} w_{j+1}$. 
Proceeding in this way, we conclude that $\bar{G}$ is a cyclic graph with a sequence of vertices $v_1w_1\ldots v_N w_N v_1$ comprising a cycle. 

Now, we define the automorphism  inducing map $\psi:\bar{V}\to \bar{V}$ by
\begin{align}
\psi(v_j) \isa  w_j\,, \quad \;\;1\leq j\leq N\,,
	\nonum
\psi(w_j) \isa  v_{j+1}\,, \quad 1\leq j \leq N\!-\!1\,, 
	\nonum
\psi(w_N)	\isa v_1
\end{align}
This map simply moves nodes along the loop
$v_1w_1\ldots v_j w_j v_{j+1}\ldots v_N w_N v_1$ by a single step, preserving connectivity (and is therefore an automorphism). Finally, it is clear that the restrictions $\psi|_V: V\to W$ and $\psi|_W:W\to V$ are bijections.
\qed

\bigskip

{\itshape Proof of Theorem \ref{th_bip2}.} $(\implies)$ Let $G=(V,E,\theta),\,G'=(V',E',\theta')$ be isomorphic multigraphs, with bijections $\pi_1:V\to V'$ and $\pi_2:E\to E'$ such that the commutative diagram \eqref{bip2} holds. 
The associated bipartite graphs $\bar{G}=(\bar{V},\bar{E})$ and $\bar{G}'=(\bar{V}',\bar{E}')$  have
\begin{align}\label{a_bip3}
\bar{V} \isa  V\cup E\,,\quad \bar{E} = \set{\set{e,v}\in \mcP_2(\bar{V})\given e\in E \text{ and } v\in \theta(e)}\,,
	\nonum
\bar{V}' \isa  V'\cup E'\,,\quad \bar{E}' = \set{\set{e',v'}\in \mcP_2(\bar{V}')\given e'\in E' \text{ and } v'\in \theta'(e')} \,.
\end{align}
The maps $\pi_{1,2}$ lift to a bijection $\psi:\bar{V}\to \bar{V}'$,
\begin{align}
\psi(a)\isa
\begin{cases}
\pi_1 (a) & \text{ if } a\in V
\\[2mm]
\pi_2(a) & \text{ if }a\in E
\end{cases}\,.
\end{align}
In turn, this extends to a bijection $\hat{\psi}: \mcP_2(\bar{V}) \to \mcP_2(\bar{V}')$. To show that $\bar{G}$ and $\bar{G}'$ are isomorphic, it needs
to be shown that the restriction $\hat{\psi}|_{\bar{E}}$ defines a bijection between $\bar{E}$ and $\bar{E}'$. Clearly $\hat{\psi}|_E$ is injective. Next, fixing an arbitrary $\set{e,v}\in \bar{E}$, one has $\hat{\psi}(\set{e,v}) = \set{\pi_2(e),\pi_1(v)}$, which satisfies the edge set criterion \eqref{a_bip3} for $E'$ due to commutativity of \eqref{bip2}. This establishes  $\hat{\psi}|_{\bar{E}}:E\to E'$ is well-defined, and bijectivity of $\pi_{1,2}$  implies this map is onto.

\medskip

$(\impliedby)$ Suppose that the bipartite graphs
$\bar{G} = (V\cup E,\,\bar{E})$ and $\bar{G}' = (V'\cup E',\,\bar{E}')$ are isomorphic. Then there is a map $\psi:V\cup E\to V'\cup E'$ that preserves connectivity. In particular, the bipartite nature of the graphs then entails that $\psi$ splits over the bipartition $V\cup E$ in two possible ways.

First, suppose that $\psi|_V:V\to V'$ and $\psi|_E:E\to E'$ are bijections. Then one may define $\pi_1:V\to V'$ and $\pi_2:E\to E'$ by $\pi_1 := \psi|_V$ and $\pi_2 := \psi|_E$. To show that this defines an isomorphism of the multigraphs $G,\,G'$, fix an arbitrary $e\in E$. Writing $\theta (e) = \set{v,w}$, it follows from the definition \eqref{a_bip3} that $\set{e,v},\,\set{e,w}\in \bar{E}$. This in turn implies via $\psi$  that $\set{\psi(e) =\pi_2 (e),\,\psi(v) = \pi_1(v)}\in \bar{E}'$ and $\set{\psi(e) =\pi_2 (e),\,\psi(w) = \pi_1(w)}\in \bar{E}'$. Finally, it follows from  definition \eqref{a_bip3} that then $\theta'(\pi_2(e)) = \set{\pi_1(v),\,\pi_2(w)}$, establishing commutativity. Therefore, $G = (V,E,\theta)$ and $G'= (V',E',\theta')$ are indeed isomorphic.

Else, let $\psi|_V:V\to E'$ and $\psi|_E:E\to V'$ be bijections. Since the $E$-nodes and $E'$-nodes all have degree 2, and $\psi$
 preserves connectivity, it follows that the $V$-nodes and $V'$-nodes all have degree 2 as well.  Thus, by Lemma \ref{lm_bip1} there is an automorphism $\bar{G}'\to \bar{G}'$ that `exchanges' the part sets $V'$ and $E'$, i.e. there is a bijection $\phi:V'\cup E' \to V'\cup E'$ that splits over the bipartition into two bijections  $\phi|_{V'}:V'\to E'$ and $\phi|_{E'}:E'\to V'$. Since the composition of isomorphisms is an isomorphism, we may replace $\psi$ by the composition $\tilde{\psi}:= \phi\circ \psi$. Then $\tilde{\psi}:V\cup E \to V'\cup E'$ is of the type considered above, allowing us to conclude that $G = (V,E,\theta)$ and $G'= (V',E',\theta')$ are isomorphic.
 \qed

%


\end{document}